\documentclass[twocolumn,english,amssymb,aps,prb,superscriptaddress,tightenlines,notitlepage]{revtex4-2}

\usepackage[T1]{fontenc}
\usepackage[utf8]{inputenc}
\usepackage{color}
\usepackage{babel}
\usepackage{amsmath}
\usepackage{amssymb}
\usepackage{wasysym}
\usepackage[normalem]{ulem}
\usepackage[pdfusetitle,
bookmarks=true,bookmarksnumbered=false,bookmarksopen=false,
 breaklinks=false,pdfborder={0 0 1},backref=false,colorlinks=true]
 {hyperref}
\hypersetup{
linkcolor=magenta,urlcolor=blue,citecolor=blue,pdfstartview={FitH},hyperfootnotes=false,bookmarks=False}

\makeatletter

\usepackage{lmodern}
\usepackage{color}
\usepackage{babel}
\usepackage{verbatim}
\usepackage{amsmath}
\usepackage{amssymb}
\usepackage{cancel}
\usepackage{graphicx}
\usepackage{esint}

\allowdisplaybreaks 
\begin{document}

\title{Itinerant magnetism in the bilayer Rashba-Hubbard model near Van Hove fillings in RPA and FLEX approaches}
\author{Taehyeok Kim}
\altaffiliation{These authors contributed equally to this work.}
\affiliation{Department of Physics and Astronomy, Seoul National University, Seoul 08826, Korea}
\author{Changhee Lee}
\altaffiliation{These authors contributed equally to this work.}
\affiliation{Department of Physics and MacDiarmid Institute for Advanced Materials and Nanotechnology, University of Otago, P.O. Box 56, Dunedin 9054,
New Zealand}
\author{Jinu Park}
\affiliation{Department of Physics and Astronomy, Seoul National University, Seoul 08826, Korea}
\author{P. M. R. Brydon}
\affiliation{Department of Physics and MacDiarmid Institute for Advanced Materials and Nanotechnology, University of Otago, P.O. Box 56, Dunedin 9054, New Zealand}
\author{Hongki Min}
\email{hmin@snu.ac.kr}
\affiliation{Department of Physics and Astronomy, Seoul National University, Seoul 08826, Korea}


\begin{abstract}
The bilayer Rashba-Hubbard model has been studied as a minimal model to capture the interplay of correlations and spin-orbit coupling in quasi-two-dimensional systems with local inversion-symmetry breaking, including CeRh$_2$As$_2$, which exhibits unconventional superconductivity. In this work, we perform an extensive comparison between the random phase approximation (RPA) and the self-consistent fluctuation-exchange (FLEX) approximation in the bilayer Rashba-Hubbard model. Both approaches yield qualitatively similar results, with leading instabilities of the Fermi liquid predominantly toward incommensurate spin-density wave states. Commensurate magnetic order is the leading instability only in a restricted range of fillings near type-II Van Hove fillings. In FLEX, the self-energy correction to the hopping parameters in the non-interacting Hamiltonian, which is neglected in the RPA, is especially significant when the interlayer hopping amplitude is much larger than the spin-dependent hopping amplitude, leading to a further enhancement of the interlayer hopping that can drive an interaction-induced Lifshitz transition. Our results are consistent with the recent identification of the incommensurate nature of antiferromagnetic order in CeRh$_2$As$_2$ and also provide further insight into the role of the non-symmorphic symmetries of the system.
\end{abstract}
\maketitle

\section{Introduction}
The appearance of superconductivity and magnetism in systems with strong spin-orbit coupling
is a subject of considerable interest in physics. This is believed to be especially relevant to the heavy fermion unconventional superconductors CeRh$_{2}$As$_{2}$ and UTe$_{2}$~\citep{Ran2019,Khim2021}. In both of these compounds, heavy ions are positioned at locally noncentrosymmetric sites which are related 
by inversion~\citep{Hazra2023}.
The lack of local inversion symmetry provides a polar environment for the $f$-electrons; this generally
gives rise to Rashba-type spin-dependent hopping~\citep{Fischer2023}, which could be significant considering 
the large atomic spin-orbit couplings of the heavy ions.  Such spin-dependent hopping provides an explanation of the anisotropic upper critical fields $H_{c2}$ in CeRh$_2$As$_2$, far exceeding the Pauli limit along the $c$-axis, reminiscent of superconductivity in non-centrosymmetric
compounds~\citep{Smidman2017}. Furthermore, spin-orbit coupling can lead to a near-degeneracy of two Cooper pairing channels with opposite parities~\citep{Yoshida2012}, which naturally explains the multiphase superconductivity in this compound. The role of spin-dependent hopping is less explored in UTe$_2$, but it has recently been shown to enable the enhancement of opposite-spin spin-triplet Cooper pairing in magnetic fields~\citep{CLee2026UTe2},  which could explain the reentrant superconductivity observed for fields along the $b$-axis.

The superconductivity of heavy fermion systems is widely believed to be mediated by electronic particle-hole fluctuations.
Indeed, magnetic transitions are observed in the aforementioned unconventional superconductors even in zero magnetic field. An antiferromagnetic state is found
in UTe$_{2}$ under pressure~\citep{Thomas2020}, close to the superconductivity's maximum critical temperature. Also, CeRh$_{2}$As$_{2}$ exhibits an antiferromagnetic order at $T_0\approx0.5\,{\rm{K}}$ preceding the superconducting transition at $T_{c}\approx0.3\,{\rm{K}}$~\citep{Khim2024uSR}. Nuclear magnetic resonance (NMR) and nuclear quadrupole resonance (NQR) measurements
reveal its coexistence with the superconducting order below $T_{c}$
~\citep{Kibune2022,Ogata2023,Ogata2024,Ogata2026}. Spin-orbit coupling is expected to have a significant effect on the magnetic order, due to the nontrivial spin texture of the electronic states and the broken spin-rotational symmetry.

The Rashba-Hubbard model has served as a minimal platform to investigate the interplay between spin-orbit coupling and many-body effects in inversion-symmetry-broken systems~\citep{Greco2018,Greco2020,Wolf2020,Beyer2023,Kawano2023}. This model can be extended to study inversion symmetric systems by adding a layer (or sublattice) degree of freedom, which is a common structural feature of the aforementioned unconventional superconductors~\citep{Hazra2023}. 
An intriguing feature of the Rashba-Hubbard model is that the Van Hove saddle point in the conventional electronic band structure on the square lattice is split into two saddle points by the Rashba-type spin-orbit coupling~\citep{Trott2020}. These are referred to as type-II Van Hove saddle points, whereas the conventional Van Hove saddle point at a time-reversal-invariant momentum is referred to as type I~\citep{Yao2015}. Such type-II Van Hove saddle points persist even in the presence of interlayer (intersublattice) hopping in a bilayer Rashba model especially when non-symmorphic symmetries enforce the vanishing of the interlayer hopping on the edges of the Brillouin zone, which is relevant to CeRh$_2$As$_2$~\citep{CLee2024}. Type-II Van Hove singularities are also generically present in non-symmorphic space groups which are favorable for $p$-wave magnetism~\citep{Yu2025pwave,CLee2025pwave}, and may play a role in stabilizing this magnetic order.

The key differences between the two types of Van Hove saddle points are that (1) the type-II Van Hove saddle points are more likely to favor incommensurate order due to their positioning away from time-reversal invariant momenta~\citep{CLee2024,CLee2026pwave}, and (2) the electronic band structure around the Van Hove singularity (VHS) of the type-II Van Hove saddle points is generically particle-hole asymmetric. 
Thus, more complicated particle-hole fluctuations are expected from the interactions among itinerant electrons around type-II Van Hove saddle points. However, this regime is only now starting to be explored~\cite{Sheerin2026}, despite its potential relevance to unconventional superconductivity and magnetism.

In this work, we perform an extensive study of the magnetic fluctuations induced by the on-site Hubbard interaction in a two-dimensional bilayer Rashba-Hubbard system subject to non-symmorphic space group symmetries using the random phase approximation (RPA) and fluctuation-exchange (FLEX) methods. Motivated by
the relevance of the VHS to CeRh$_{2}$As$_{2}$ from angle-resolved photoemission spectroscopy studies~\citep{Wu2024ARPES,BChen2024ARPES,XChen2024ARPES}, we consider fillings near the VHS for a range of microscopic parameters yielding different Fermi surface topologies. We first discuss the leading particle-hole instabilities of the model within the random phase approximation where the self-energy corrections are neglected. Then, the effect of the on-site Hubbard-type interaction in two limits of the non-trivial hopping amplitudes is explored by adopting the FLEX method. We conclude this work with a summary of our results and implications for CeRh$_{2}$As$_{2}$.

\section{Bilayer Rashba-Hubbard model subject to non-symmorphic symmetry}
\subsection{Model and Band Structure}
The two-dimensional (2D) bilayer Rashba-Hubbard model involves layer
degrees of freedom related via inversion and electronic spin degrees
of freedom, and its total Hamiltonian $\hat{H}=\hat{H_0}+\hat{H}_U$ consists of the Hubbard interaction $\hat{H}_U$ and the non-interacting Hamiltonian $\hat{H}_0$. The Hubbard interaction is written as
\begin{equation}
\hat{H}_{U}=U\sum_{\vec{R},\tau}\hat{c}_{\vec{R},\tau,\uparrow}^{\dagger}\hat{c}_{\vec{R},\tau,\downarrow}^{\dagger}\hat{c}_{\vec{R},\tau,\downarrow}\hat{c}_{\vec{R},\tau,\uparrow},
\end{equation}
with the summation over the lattice vectors $\vec{R}$ and the layers $\tau=A,B$. $\hat{c}_{\vec{R},\tau,\uparrow(\downarrow)}$ is the annihilation operator for the spin-up (down) electron at a unit cell indicated by $\vec{R}$ in the layer $\tau$.
\begin{figure}
\includegraphics[width=0.6\columnwidth]{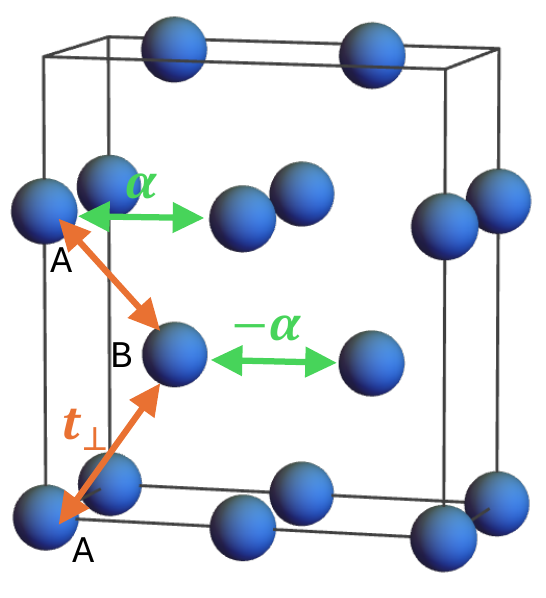}
\caption{\label{fig:Crystal}Crystal structure of CeRh$_2$As$_2$. Only cerium atoms and the non-trivial hopping amplitudes are illustrated for conciseness.}
\end{figure}
\begin{figure*}
\includegraphics[width=0.95\textwidth]{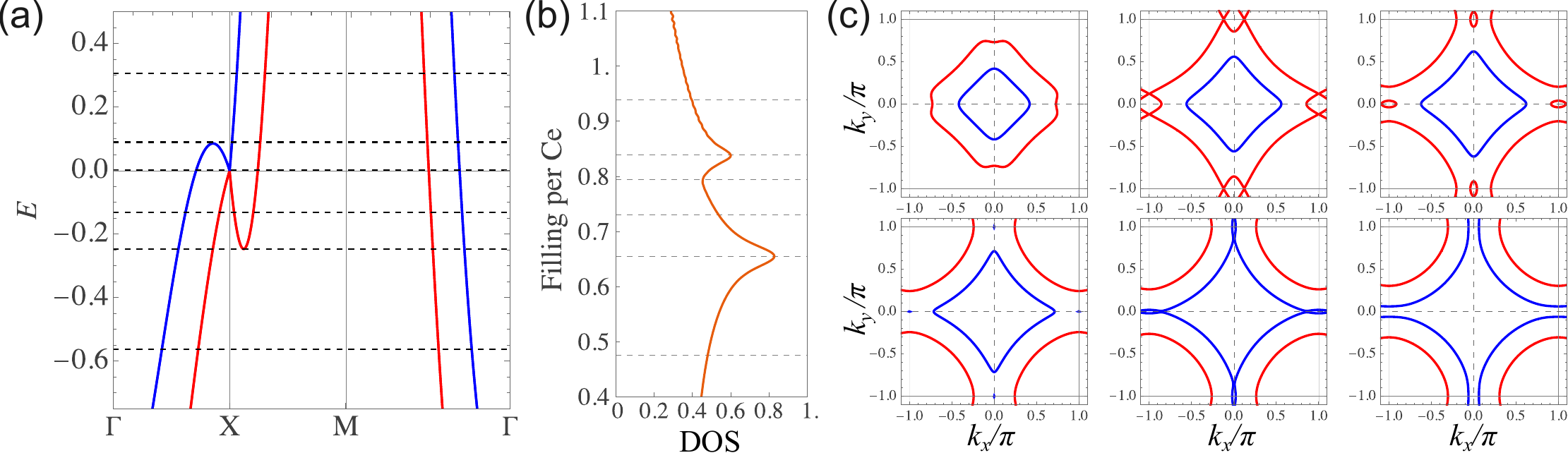}
\caption{Band structure and Fermi surface for representative parameter
values. (a) The band structure and (b) the density of states obtained by taking the derivative of the total electron density with respect to the chemical potential ${\rm d}n_{\rm e}(\mu)/{\rm d}\mu$ at $T=0.01$ with $(t_{2},t_{\perp},\alpha)=(-0.3,0.1,0.4)$. The dashed lines in (a) and (b) indicate the Fermi level and the filling factor at which the Fermi surfaces in (c) are drawn. The Fermi surfaces in (c) are displayed sequentially from the top-left to the bottom-right panel, corresponding to incrementally higher filling and Fermi level. The gray lines in the figures for the Fermi surface in (c) depict the first Brillouin zone.}\label{fig:BandStructure1}
\end{figure*}
\begin{figure*}
\includegraphics[width=0.95\textwidth]{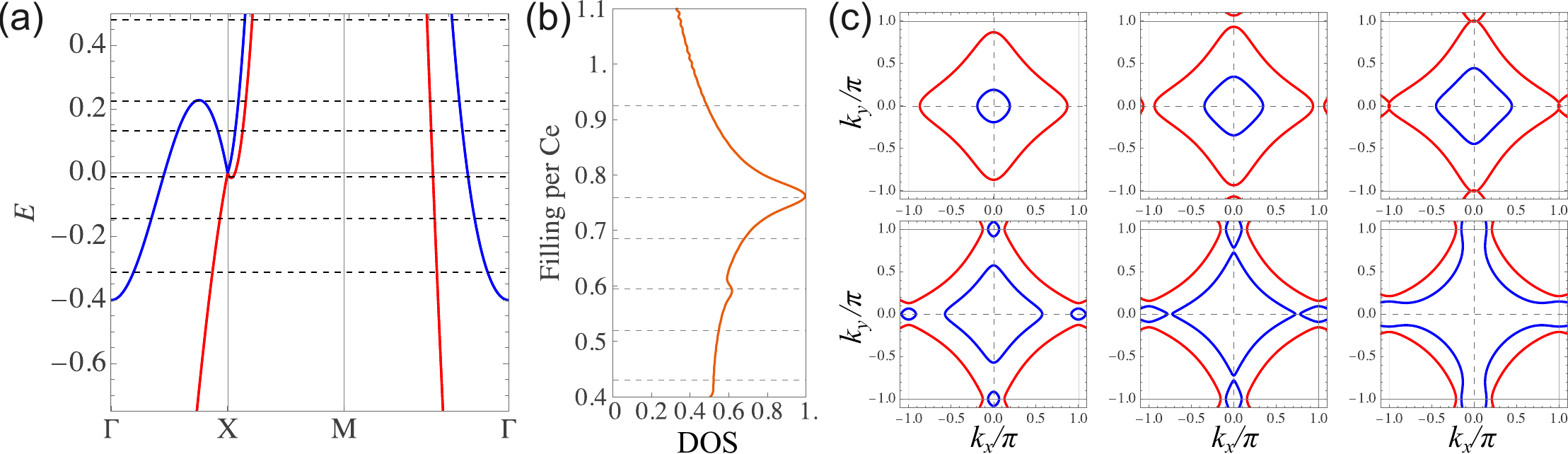}
\caption{Same as Fig.~\ref{fig:BandStructure1} but for $(t_{2},t_{\perp},\alpha)=(-0.3,0.3,0.1)$.}\label{fig:BandStructure2}
\end{figure*}

The non-interacting Hamiltonian $\hat{H}_0=\sum_{\vec{k}}\hat{c}_{\vec{k}}^{\dagger}h_{\vec{k}}\hat{c}_{\vec{k}}$ is constrained by time-reversal and inversion symmetries. When the inversion symmetry exchanges the two layers, $h_{\vec{k}}$ can be written as
\begin{equation}
h_{\vec{k}}=\{\varepsilon_{0,\vec{k}}\tau_{0}+\varepsilon_{x,\vec{k}}\tau_{x}+\varepsilon_{y,\vec{k}}\tau_{y}\}s_{0}+\tau_{z}(\vec{\alpha}_{\vec{k}}\cdot\vec{s}),\label{eq:h(k)}
\end{equation}
where $\hat{c}_{\vec{k}}=(\hat{c}_{\vec{k},A,\uparrow},\hat{c}_{\vec{k},A,\downarrow},\hat{c}_{\vec{k},B,\uparrow},\hat{c}_{\vec{k},B,\downarrow})^{T}$
is the spinor for electrons with layer ($A/B$) and spin
($\uparrow/\downarrow$) degrees of freedom. $\tau_{i}$ and $s_{i}$
are the Pauli matrices acting on the layer and spin degrees
of freedom, respectively. Here, $\varepsilon_{0,\vec{k}}$ and $\varepsilon_{x(y),\vec{k}}$ correspond to the intralayer and interlayer hopping terms, respectively, while $\vec{\alpha}_{\vec{k}}$ captures the spin-dependent hopping. 
The eigenenergies of the Hamiltonian in Eq.~\eqref{eq:h(k)} are given by 
$\xi_{\pm,\vec{k}} = \varepsilon_{0,\vec{k}} \pm \sqrt{\varepsilon_{x,\vec{k}}^2 + \varepsilon_{y,\vec{k}}^2 + |\vec{\alpha}_{\vec{k}}|^2}$.

The annihilation operators $\hat{c}_{\vec{k},\tau,s}$ ($\tau=A,B$, $s=\uparrow,\downarrow$)
are defined as 
\begin{equation}
\hat{c}_{\vec{k},\tau,s}=\frac{1}{\sqrt{N}}\sum_{\vec{R}}e^{-i\vec{k}\cdot(\vec{R}+\vec{r}_{\tau})}\hat{c}_{\vec{R},\tau,s},
\end{equation}
where $N$ is the number of lattice vectors $\vec{R}$. $\vec{r}_{A}$
and $\vec{r}_{B}$ denote the positions of the atoms in layers $A$
and $B$, respectively, within a unit cell, measured relative to the
unit-cell origin. Under a symmetry operation $\hat{O}=\{O|\vec{\tau}\}$ with a point group element $O$ and a (half) lattice translation $\vec{\tau}$, the field operator transforms as
\begin{equation}
\hat{O}^{-1}\hat{c}_{R\vec{k},\tau,s}\hat{O}=e^{-iR\vec{k}\cdot\vec{\tau}}[D(O)]_{\tau s;\tau's'}\hat{c}_{\vec{k},\tau',s'}.
\end{equation}
Note that the representation matrix $D(O)$ does not depend on the momentum $\vec{k}$.

Since the model involves a single identical orbital per site, the sublattice part of all the representation matrices $D(R)$ should be proportional to either $\tau_0$ or $\tau_x$. In particular, the inversion symmetry ($\cal P$), time-reversal symmetry ($\cal T$), and glide symmetry combining reflection about the $xy$-plane ($m_z$) with a half-translation, denoted by $g_z=\{m_z| (\frac{a}{2}, \frac{a}{2}, 0) \}$, can be represented by
\begin{equation}
D({\cal P})=\tau_{x}s_{0},\quad D({{\cal T}})=U_{T}{\cal K},\quad D({m}_{z})=\tau_{x}s_{z},
\end{equation}
respectively, with  $U_{T}=i\tau_{0}s_{y}$ and the complex conjugation ${\cal K}$.
The glide symmetry $g_{z}$ enforces
$\varepsilon_{y,\vec{k}}$ and $\alpha_{z,\vec{k}}$ to vanish in our two-dimensional momentum space. Thus, $\vec{\alpha}_{\vec{k}}=(\alpha_{x,\vec{k}},\alpha_{y,\vec{k}})$ will be understood henceforth. It should be noted
that the mirror symmetry $m_{z}$ exchanges the layers, since otherwise
the two-fold rotation $C_{2z}$ about the $z$-axis becomes a screw
symmetry which is not compatible with a two-dimensional structure.

Another implication drawn from the involvement of a single orbital per site is that $\tau_x s_0$ should transform trivially under all space-group symmetries. Therefore, its coefficient $\varepsilon_{x,\vec{k}}$ should transform trivially as well. This leaves us with two cases to consider: symmetry allows $\varepsilon_{x,\vec{k}}$ to be finite or to vanish on the zone boundary. The latter case, which can occur when the system is subject to a non-symmorphic symmetry, is intriguing because a four-fold degenerate Dirac node is enforced at the high-symmetry points on the zone boundary. The presence of the Dirac node in this model prevents a band insulator phase around half filling. To investigate particle-hole fluctuations led by itinerant electrons over an extensive range of parameters in the Hamiltonian, we consider the second case.

Concerning the spin-dependent hopping parameters $\vec{\alpha}_{\vec{k}}$, their explicit form depends on the site symmetries of the sublattice. For example, $\vec{\alpha}_{\vec{k}}=(+\sin(k_y),-\sin(k_x))$ or $(+\sin(k_y),+\sin(k_x))$ when the site symmetry group of a sublattice is isomorphic to the point group $C_{4v}$ or $D_{4}$, respectively. However, as $\alpha_{z,\vec{k}}$ should vanish in a two-dimensional locally noncentrosymmetric system, all the possible cases are related through rotations in spin space. For conciseness, we will refer to the spin-dependent hopping amplitude $\alpha$ as the Rashba spin-orbit coupling throughout this work.

As a result, we can take a model with an interlayer hopping vanishing on the zone boundary and Rashba-type spin-orbit coupling as a representative model of the two-dimensional spin-orbit coupled bilayer Hubbard model.~To be specific, 
we use $\varepsilon_{x,\vec{k}}=4t_{\perp}\cos(k_{x}/2)\cos(k_{y}/2)$
and $\vec{\alpha}_{\vec{k}}=\alpha(\partial_y \varepsilon_{0,\vec{k}},-\partial_x \varepsilon_{0,\vec{k}})$ throughout this work where the electronic hoppings associated with $t_\perp$ and $\alpha$ are illustrated in Fig.~\ref{fig:Crystal}.  $\varepsilon_{0,\vec{k}}=-2t_{1}(\cos k_{x}+\cos k_{y})-4t_{2}\cos k_{x}\cos k_{y}-\mu$ is the intralayer hopping with the Fermi level $\mu$ and the hopping amplitudes $t_{1}$ and $t_{2}$
between the nearest neighbors and the next-nearest neighbors, respectively. $t_{1}$ will be used as the unit of energy throughout this work.

Figures~\ref{fig:BandStructure1} and ~\ref{fig:BandStructure2} show the band structures for a set of representative choices of $(t_{2},t_{\perp},\alpha)$ and the Fermi surfaces in the vicinity of VHSs along with the density of states in the non-interacting limit. When the Rashba spin-orbit coupling $\alpha$ is larger than the interlayer hopping $t_\perp$, both type-II VHSs give rise to pronounced peaks in the density of states, as shown in Fig.~\ref{fig:BandStructure1}(b). Meanwhile, in the case where $\alpha$ is smaller than the interlayer hopping $t_\perp$, the Van Hove singularity associated with the saddle point in the valence band depicted in red in Fig.~\ref{fig:BandStructure2}(a) exhibits a relatively weak feature compared to that associated with the Van Hove saddle point in the conduction band.

\subsection{Susceptibility and Particle-Hole Instabilities}

We first investigate the particle-hole instabilities in the 2D bilayer
Rashba-Hubbard system within the RPA over a
broad range of microscopic parameters, namely the ratio between $\alpha$ and $t_{\perp}$, which characterizes the relative significance of the spin-orbit coupling (SOC) over the interlayer hopping, and the filling factor $n$. 

Given the four degrees of freedom for electrons, there are $4^{2}\times4^{2}$
particle-hole (ph) susceptibilities, which are given by
\begin{equation}
\chi_{ij;kl}(q)=\int_{k}G_{ik}(k+q)G_{lj}(k),\label{eq:chi}
\end{equation}
where $\int_{k}\equiv\frac{1}{\beta N_{\rm latt}}\sum_{\omega_{n},\vec{k}}$ with
the inverse temperature $\beta=1/T$, the number of lattice sites $N_{\rm latt}$, and $q=(i\Omega_{m},\vec{q})$
where $\Omega_{m}=2\pi mT$ is the bosonic Matsubara frequency. $G(k)$
is the Green's function with $k=(i\omega_{n},\vec{k})$ and the fermionic Matsubara
frequency $\omega_{n}=\pi T(2n+1)$. The momentum integration is carried
over the first Brillouin zone (FBZ). $ij$ and $kl$ are composite indices corresponding to the pair $(i,j)$ and the pair $(k,l)$, respectively. Here, each of $i,j,k,l\in\{A\uparrow,A\downarrow,B\uparrow,B\downarrow\}$ labels the sublattice and spin degrees of freedom.

Since the Hubbard interaction is a local interaction involving electrons within the same layer, it couples only those components of $\chi$ for which the two indices in each pair, $(i,j)$ and $(k,l)$, have the same layer index. There are $8\times8$ such components, which are associated with the eight ph channels represented by matrices $\tau_{0}s_{\mu}/2$
and $\tau_{z}s_{\mu}/2$ with $\mu=0,x,y,z$. To be specific, the
channels with $\mu\neq0$ represent spin fluctuations with the
following modulation of magnetic moments:
\begin{align}
S_{0\mu,\vec{q}}(\vec{r})= & \hat{s}_{\mu}{\rm Re}\big[\sum_{\vec{R},\tau}\delta(\vec{r}-\vec{R}-\vec{r}_{\tau})e^{i\vec{q}\cdot \vec{R}}\big],\\
S_{z\mu,\vec{q}}(\vec{r})= & \hat{s}_{\mu}{\rm Re}\big[\sum_{\vec{R},\tau}[\tau_z]_{\tau,\tau}\delta(\vec{r}-\vec{R}-\vec{r}_{\tau})e^{i\vec{q}\cdot \vec{R}}\big],
\end{align}
for $\tau_{0}s_{\mu}/2$ and $\tau_{z}s_{\mu}/2$, respectively, which describe fluctuations with the same and the opposite directions of the magnetic moments between the layers. We
refer to these eight ph channels as the intralayer ph channels. The susceptibility matrix $\tilde{\chi}$ between these eight intralayer
ph channels is obtained by 
\begin{equation}
[\tilde{\chi}(q)]_{MN}=\sum_{i,j,k,l}M_{ji}\chi_{ij;kl}(q)N_{kl},\label{eq:chi_phchannel}
\end{equation}
with $M,N\in\{\frac{1}{2}\tau_{\mu}s_{\nu}|\mu\in\{0,z\},\nu\in\{0,x,y,z\}\}$.

Using the non-interacting Green's function derived from $h(\vec{k})$ in Eq.~(\ref{eq:h(k)}), we derive the bare susceptibility matrix $\tilde{\chi}_{0}(q)$ of the intralayer ph channels. We find that it can be decomposed into two $4\times4$ blocks as follows:
\begin{equation}
\tilde{\chi}_{0}(q)=\chi_{{\rm trivial}}(q)I_{8}+\tilde{\chi}_{+}(q)\oplus\tilde{\chi}_{-}(q),\label{eq:chi_bare_block}
\end{equation}
where $\chi_{{\rm trivial}}(q)\equiv\int_{k}\frac{g_{k}g_{k+q}}{E_{k,q}}$
with $g_{k}\equiv i\omega_n-\varepsilon_{0,\vec{k}}$ and $E_{k,q}=\{g_{k}^{2}-\varepsilon_{x,\vec{k}}^{2}-|\vec{\alpha}_{\vec{k}}|^{2}\}\{g_{k+q}^{2}-\varepsilon_{x,\vec{k}+\vec{q}}^{2}-|\vec{\alpha}_{\vec{k}+\vec{q}}|^{2}\}$.
$\tilde{\chi}_{+}(q)$ and $\tilde{\chi}_{-}(q)$ are the components of the susceptibilities
for the ph channels $\{\tau_{0}s_{0},\tau_{0}s_{z},\tau_{z}s_{x},\tau_{z}s_{y}\}$
and $\{\tau_{z}s_{0},\tau_{z}s_{z},\tau_{0}s_{x},\tau_{0}s_{y}\}$,
respectively, which are given by 
\begin{align}
\tilde{\chi}_{\pm}(q) & =\int_{k}\frac{\tilde{\chi}_{s}(q)}{E_{k,q}}\pm\frac{\varepsilon_{x,\vec{k}}\varepsilon_{x,\vec{k}+\vec{q}}}{E_{k,q}}\left(\begin{matrix}1\\
 & 1\\
 &  & -1\\
 &  &  & -1
\end{matrix}\right),\label{eq:chi_subblocks}\\
\tilde{\chi}_{s}(q) & =\left(\begin{matrix}A_{0} & -A_{y} & B_{xx} & B_{xy}\\
A_{y} & -A_{0} & -B_{yy} & B_{yx}\\
B_{xx} & B_{yy} & A_{z} & A_{x}\\
B_{xy} & -B_{yx} & A_{x} & -A_{z}
\end{matrix}\right),
\end{align}
where $A_{\gamma}\equiv\sum_{\mu,\nu\in\{x,y\}}\alpha_{\mu,\vec{k}+\vec{q}}[\sigma_{\gamma}]_{\mu \nu}\alpha_{\nu,\vec{k}}$ and $B_{\gamma\nu}=(g_{k},g_{k+q})\sigma_{\gamma}(\alpha_{\nu,\vec{k}},\alpha_{\nu,\vec{k}+\vec{q}})^{T}$ with the Pauli matrices $\sigma_{\gamma}$. The analytical expressions of the integrand for $\tilde{\chi}_\pm(\vec{q})$ at $\vec{q}=(0,0)$ and $\vec{q}=(\pi,\pi)$ are provided in Appendix~\ref{App:chi_at_commensurate}.



\begin{figure*}
\includegraphics[width=0.95\textwidth]{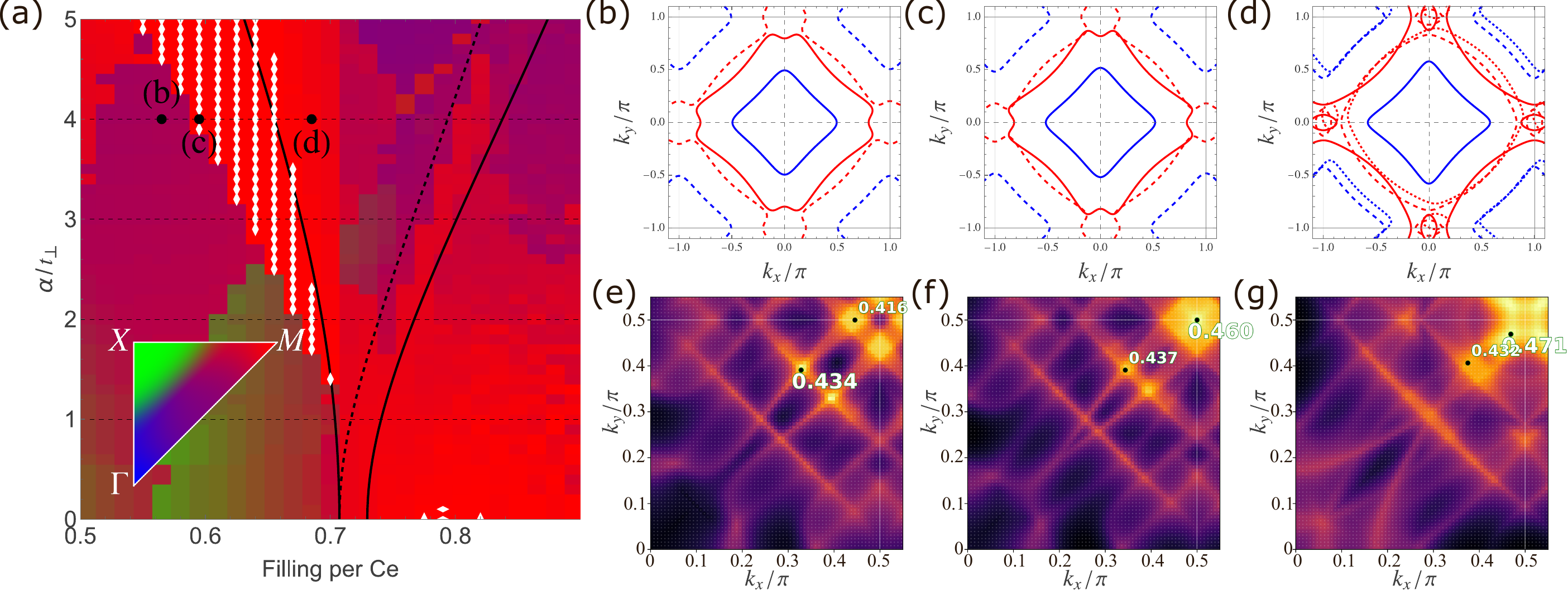}
\caption{(a) The particle-hole phase diagram for $0\le \alpha/{t_{\perp}}\le5$ with $t_{2}=-0.3$ and $t_{\perp}=0.1$. The overall background color represents the position of the ordering vector $\vec{q}$ in the Brillouin zone, as indicated by the color scheme in the inset. The black lines denote the fillings at Van Hove singularities at the corresponding parameters, while the black dashed line traces the filling at which the Fermi level coincides with the Dirac nodal point at the $X=(\pi,0)$ point. The diamond-shaped symbols indicate that the ordering vector of the leading instability is located exactly at a time-reversal invariant momentum. (b-d) show the original Fermi surface (solid line) and the shifted Fermi surface (dashed line) obtained by using the parameters marked in (a). (e-g) display the maximum eigenvalues of $\tilde{g}\tilde{\chi}_{0}(\vec{q})$ at each $\vec{q}$ in a quarter of the first Brillouin zone.
The dotted lines in (d) represent the Fermi surface shifted by $\vec{q}$ at which the maximum eigenvalue of $\tilde{g}\tilde{\chi}_0(\vec{q})$ is located in (g). 
The ordering vectors associated with the leading and the second leading instabilities according to the Stoner criterion are marked by dots.}\label{fig:BareChi_1}
\end{figure*}

In the RPA, the dressed static susceptibility $\tilde{\chi}_{\rm RPA}$ for the intralayer ph channels is obtained by $\tilde{\chi}_{\rm RPA}(\vec{q}) \equiv\tilde{\chi}_{0}(\vec{q})(1-\tilde{g}\tilde{\chi}_{0}(\vec{q}))^{-1}$. Here, $\tilde{g}={\rm diag}(U,-U,-U,-U,U,-U,-U,-U)$ with $U>0$ is the $8\times8$ matrix representing the repulsive Hubbard interaction in the basis of the intralayer particle-hole channels, where the $+U$ and $-U$ elements correspond to the ph fluctuations in the charge and spin sectors, respectively. The leading ph instability of the Fermi liquid is determined by Stoner's criterion, which is equivalent to finding the eigenvector of the matrix $\tilde{g}\tilde{\chi}_{0}(\vec{q})$ with the most \textit{positive} eigenvalue; i.e., the most \textit{negative} eigenvalue of $\chi_0(\vec{q})$ in the spin sectors.

\section{Particle-hole instabilities \\ in the random phase approximation}

In this section, we present the particle-hole phase diagram with respect to the relative strength of the hopping parameters and the filling obtained from the bilayer Rashba-Hubbard model in the RPA and give a detailed analysis of the commensurate instabilities appearing in the phase diagram.
\subsection{Dominant spin-orbit coupling regime}
We first discuss the case where the Rashba spin-orbit coupling $\alpha$ is larger than the interlayer hopping $t_\perp$.
Figure~\ref{fig:BareChi_1}(a) shows the particle-hole phase diagram determined based on the aforementioned Stoner criterion in the RPA. The color code represents the position of the ordering vector for the leading instability in the two-dimensional momentum space as shown in the inset. Two solid black lines and a dashed black line indicate the fillings at which Van Hove singularities and the Dirac nodal point are located at the Fermi level, respectively.

As shown in Fig.~\ref{fig:BareChi_1}(a), when $\alpha > t_{\perp}$ the leading ph instability is predominantly antiferromagnetic with an ordering vector around the time-reversal invariant momentum $M(\pi,\pi)$ or the high-symmetry line $\Sigma(k,k)$ across a broad range of parameters regardless of filling. This behavior is consistent with the result from the single-layer Rashba system studied in Ref.~\cite{Greco2020}, but we do not obtain a region with dominant ferromagnetic fluctuations in our result.

Although incommensurate orderings mostly prevail across the phase diagram, a unit-cell doubling antiferromagnetic ordering with $\vec{q}=(\pi,\pi)$ emerges when the filling is slightly below the valence-band Van Hove singularity. This phase, depicted by white vertically elongated diamonds, is characterized by out-of-plane magnetic moments. To understand the emergence and the disappearance of the unit-cell doubling antiferromagnetism in this region, we examine the Fermi surfaces [Figs.~\ref{fig:BareChi_1}(b-d)] and the associated map of the maximal eigenvalues of $\tilde{g}\tilde{\chi}_{0}(\vec{q})$ [Figs.~\ref{fig:BareChi_1}(e-g)] at the points marked in Fig.~\ref{fig:BareChi_1}(a). The blue and red solid lines in Figs.~\ref{fig:BareChi_1}(b-d) depict the Fermi surfaces from the conduction ($\xi_{+,\vec{k}}$) and the valence ($\xi_{-,\vec{k}}$) bands, respectively. The dashed lines in Figs.~\ref{fig:BareChi_1}(b-d) represent the Fermi surfaces shifted by $(\pi,\pi)$, whereas the dotted lines in Fig. ~\ref{fig:BareChi_1}(d) represent the Fermi surface shifted by the $\vec{q}$ corresponding to the maximum in Fig.~\ref{fig:BareChi_1}(g).


As shown in Fig.~\ref{fig:BareChi_1}(b), there is no noticeable ph nesting between the Fermi surfaces. Meanwhile, the ph nesting marked by a black arrow in Fig.~\ref{fig:BareChi_1}(c) between the Fermi surfaces from the valence band (red) occurs, which we refer to as the intraband nesting, as it involves the Fermi surface and the shifted Fermi surface from the same band. This ph nesting enhances the susceptibility at the commensurate ordering vector $\vec{q}=(\pi,\pi)$ as shown in Figs.~\ref{fig:BareChi_1}(e-f):  the point $(\pi,\pi)$ which is a local minimum in Fig.~\ref{fig:BareChi_1}(e) is turned into the maximum of $\tilde{g}\tilde{\chi}_{0}(\vec{q})$ in Fig.~\ref{fig:BareChi_1}(f).

As the filling is increased further beyond the valence-band Van Hove singularity, small hole pockets appear around the $X$ points at $\vec{k}=(\pi,0)$ and $\vec{k}=(0,\pi)$, which originate from the Dirac nodal points enforced by non-symmorphic symmetry. These hole pockets around the Dirac nodal points introduce an additional nesting avenue for the Fermi surface; as a result, the unit-cell doubling antiferromagnetic instability gives way to  an incommensurate instability. In Fig.~\ref{fig:BareChi_1}(d), the dotted lines illustrate the Fermi surface shifted by an incommensurate vector $\vec{q}$ where the largest eigenvalue of $\tilde{g}\tilde{\chi}_{0}(\vec{q})$ is found. It is marked by a dot in  Fig.~\ref{fig:BareChi_1}(g). The ph nesting marked by a gray arrow occurs between the hole pocket shifted by $\vec{q}$ (the red dotted line) and the large Fermi surface (the red solid line). Meanwhile, the ph nesting marked by a black arrow persists, ensuring that $\tilde{g}\tilde{\chi}_{0}(\vec{q})$ retains its peak near $(\pi,\pi)$.

As mentioned, the commensurate antiferromagnetic instability that our result suggests is characterized by a staggered magnetic moment along the out-of-plane direction rather than an in-plane direction. This can be understood by examining the difference between the susceptibilities $\tilde{\chi}^{\rm AFM}_{z}\equiv\tilde{\chi}_{\tau_0s_z,\tau_0s_z}(\pi,\pi)=\tilde{\chi}_{\tau_zs_z,\tau_zs_z}(\pi,\pi)$ and $\tilde{\chi}^{\rm AFM}_{xy}\equiv\tilde{\chi}_{\tau_0,s_i,\tau_0,s_i}(\pi,\pi)=\tilde{\chi}_{\tau_z,s_i,\tau_z,s_i}(\pi,\pi)$ ($i=x,y$) for antiferromagnetic ordering with magnetic moments perpendicular and parallel to the basal plane of the tetragonal system, respectively. 
The difference between them is given by
\begin{align}
\tilde{\chi}^{\rm AFM}_{z}-\tilde{\chi}^{\rm AFM}_{xy}=& \int_{\vec k} \bigg[\sum_{\lambda=\pm}\frac{\tanh\frac{\xi_{\lambda,\vec{k}}}{2T}-\tanh\frac{\xi_{\lambda,\vec{k}+\vec{q}}}{2T}}{2(\xi_{\lambda,\vec{k}}-\xi_{\lambda,\vec{k}+\vec{q}})} \label{eq:pipiordering}\\
&-\frac{\tanh\frac{\xi_{+,\vec{k}}}{2T}-\tanh\frac{\xi_{-,\vec{k}+\vec{q}}}{2T}}{\xi_{+,\vec{k}}-\xi_{-,\vec{k}+\vec{q}}}\bigg]f_{\vec{q}}(\vec{k}),\nonumber
\end{align}
with $\vec{q}=(\pi,\pi)$ and
\begin{equation}
f_{\vec{q}}(\vec{k})=\frac{\vec{\alpha}_{\vec{k}}\cdot \vec{\alpha}_{\vec{k}+\vec{q}}}{\sqrt{(\varepsilon^{2}_{x,\vec k}+|\vec{\alpha}_{\vec k}|^2)(\varepsilon^{2}_{x,\vec{k}+\vec{q} }+|\vec{\alpha}_{\vec{k}+\vec{q}}|^2)}}.
\end{equation}

Note that the factor $f_{\vec{q}}(\vec k)$ is non-positive and appreciably finite for all $\vec{k}$ in our case (see 
Appendix~\ref{App:chi_at_commensurate}). As a result, the terms in the bracket of the integrand in Eq.~\eqref{eq:pipiordering} determine the nature of the leading magnetic ordering at the ordering vector $\vec{q}=(\pi,\pi)$. Here, the first term in the bracket captures the intraband nesting, while the second term is related to the interband nesting. As depicted in Fig.~\ref{fig:BareChi_1}(c), intraband nesting occurs when the unit-cell doubling instability dominates, and thus $\tilde{\chi}^{\rm AFM}_{z} < \tilde{\chi}^{\rm AFM}_{xy}$ is expected to occur at low temperature from Eq.~\eqref{eq:pipiordering} indicating the stronger instability in the antiferromagnetic channel with the out-of-plane magnetic moment than that with the in-plane moment. Although Eq.~\eqref{eq:pipiordering} does not forbid the in-plane antiferromagnetic instabilities, we find that they are weaker than the incommensurate instabilities across the range of $t_2$ considered here (see Appendix~\ref{App:alpha>>t_perp} for further results).

\begin{figure*}
\includegraphics[width=0.95\textwidth]{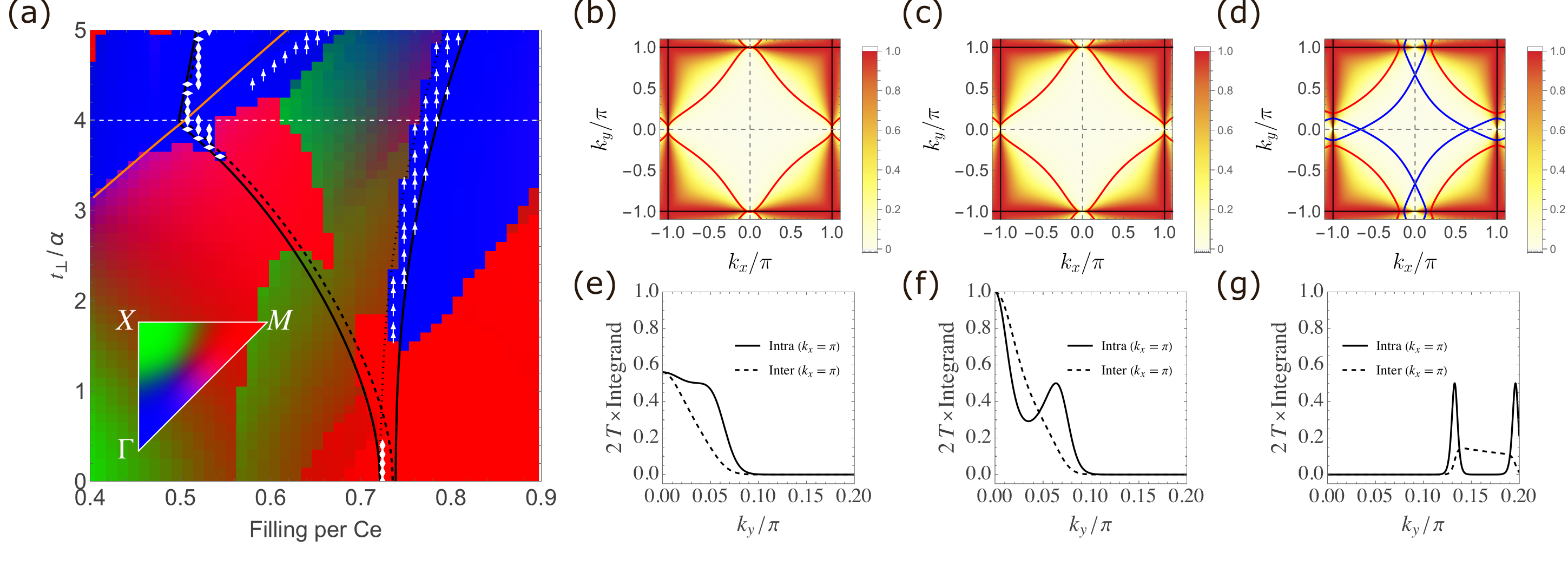}
\caption{(a) The particle-hole phase diagram for $0\le t_{\perp}/{\alpha} \le5$ with $t_{2}=-0.3$ and $\alpha=0.1$. The overall background color represents the position of the ordering vector $\vec{q}$ in the Brillouin zone, as indicated by the color scheme in the inset. 
The black lines denote the fillings at Van Hove singularities at the corresponding parameters, while the black dashed line traces the filling at which the Fermi level coincides with the Dirac nodal point at $X=(\pi,0)$, and the orange line marks the Lifshitz transition where the Fermi surface of the conduction band disappears. The vertically (horizontally) elongated diamonds mark where the out-of-plane (in-plane) A-type antiferromagnetic instability is obtained as the leading instability. The arrows indicate the points where the out-of-plane ferromagnetic instability is the leading particle-hole instability. (b-d) show the Fermi surfaces for $t_\perp=4\alpha$ from the valence (red) and conduction (blue) bands at fillings for the valence-band Van Hove singularity, Dirac node, and conduction-band Van Hove singularity (marked by yellow circles in (a)), respectively, with the distribution of $f_{0}(\vec{k})$ in the background. (e-g) show the intraband (solid line) and interband (dashed line) parts of the integrand in Eq.~\eqref{eq:K} multiplied by $2T$ along the line $k_x=\pi$.
}\label{fig:BareChi_2}
\end{figure*}

\subsection{Weak spin-orbit coupling regime} \label{sec:RPA_tperp>>alpha}

We investigate the ph instabilities within the RPA in the limit of strong interlayer hopping, $t_\perp \gg \alpha$. This limit is of particular importance because the non-symmorphic symmetry associated with the interlayer hopping substantially modifies the band structure, leading to a strong deviation from the single-layer Rashba model. Figure~\ref{fig:BareChi_2}(a) shows the calculated ph phase diagram. Similar to Fig.~\ref{fig:BareChi_1}(a), the colors indicate the ordering vector of the leading instability, with white markers denoting commensurate orders.

Compared to the large-$\alpha$ regime, a wider region is dominated by instabilities near the $\Gamma$ point, $\vec{q}=(0,0)$, where commensurate orders emerge. Specifically, the white vertical arrows indicate the out-of-plane ferromagnetic (FM) instability characterized by $\tau_{0}s_z$. The white vertically (horizontally) elongated diamonds denote the A-type antiferromagnetic order with out-of-plane (in-plane) staggered moments, represented by $\tau_{z}s_z$ ($\tau_{z}s_{x,y}$). This order features intralayer ferromagnetic and interlayer antiferromagnetic coupling.

Another key distinction from the $\alpha \gg t_\perp$ regime is the emergence of a Lifshitz transition, where the conduction-band electron pocket at the $\Gamma$ point vanishes. The band splitting at $\Gamma$ increases with $t_\perp$, eventually pushing the conduction band bottom above the Fermi level and thereby driving this transition. The orange line in Fig.~\ref{fig:BareChi_2}(a) marks this Lifshitz transition.

For a systematic understanding of the competition between these phases and their spin orientations, we define the susceptibility differences $\delta\tilde{\chi} \equiv \tilde{\chi}_z^{\rm FM} - \tilde{\chi}_z^{\rm A}=\tilde{\chi}_{xy}^{\rm FM} - \tilde{\chi}_{xy}^{\rm A}$ and $K \equiv \tilde{\chi}_z^{\rm A} - \tilde{\chi}_{xy}^{\rm A} = \tilde{\chi}_z^{\rm FM} - \tilde{\chi}_{xy}^{\rm FM}$, where $\tilde{\chi}^{\rm FM}_{z}\equiv\tilde{\chi}_{\tau_{0}s_z,\tau_{0}s_z}(\vec{0})$, $\tilde{\chi}^{\rm FM}_{xy}\equiv\tilde{\chi}_{\tau_{0}s_{x,y},\tau_{0}s_{x,y}}(\vec{0})$, $\tilde{\chi}^{\rm A}_{z}\equiv\tilde{\chi}_{\tau_{z}s_z,\tau_{z}s_z}(\vec{0})$, and $\tilde{\chi}^{\rm A}_{xy}\equiv\tilde{\chi}_{\tau_{z}s_{x,y},\tau_{z}s_{x,y}}(\vec{0})$ are the susceptibilities of the relevant $\vec{q}=(0,0)$ ph channels. These differences can be compactly expressed using the common part of the integrand:
\begin{equation}
I(\vec{k}, T) = \sum_{\lambda=\pm}\frac{ {\rm sech}^2 \frac{\xi_{\vec{k},\lambda}}{2T}}{4T} - \frac{\tanh \frac{\xi_{\vec{k},+}}{2T} - \tanh \frac{\xi_{\vec{k},-}}{2T}}{\xi_{\vec{k},+} - \xi_{\vec{k},-}},\label{eq:kernel}
\end{equation}
where the first and second terms represent the intraband and interband contributions, respectively. The susceptibility differences are then given by
\begin{align}
\delta\tilde{\chi}= & -\int_{\vec{k}}2\big(1-f_0(\vec{k})\big)\,I(\vec{k},T),\label{eq:deltachi}\\
K=&\int_{\vec{k}} f_{0}(\vec{k})\,I(\vec{k},T),\label{eq:K}
\end{align}
where $f_0(\vec{k})=|\vec{\alpha}_{\vec{k}}|^2/(\varepsilon_{x,\vec{k}}^2+|\vec{\alpha}_{\vec{k}}|^2)$ is appreciable only near the zone boundaries, while $1-f_{0}(\vec{k})$ dominates the interior of the zone but is forced to vanish at the zone boundary by non-symmorphic symmetry. The sign of $\delta\tilde{\chi}$ determines the dominant channel: $\delta\tilde{\chi}>0$ favors A-type AFM as the leading instability in the spin sector, while $\delta\tilde{\chi}<0$ favors FM. Meanwhile, $K$ determines the direction of the magnetic moments: they are in-plane (out-of-plane) when $K>0$ ($K<0$).

First, we analyze the competition between FM and A-type AFM orders dictated by $\delta\tilde{\chi}$ in Eq.~\eqref{eq:deltachi}. As shown in Fig.~\ref{fig:BareChi_2}(a), A-type AFM prevails near the valence-band VHS and the Dirac node fillings, whereas FM emerges near the conduction-band VHS. This contrasting behavior stems from the weighting factor $1-f_0(\vec{k})$ in Eq.~\eqref{eq:deltachi}. Near the valence-band VHS, the dominant spectral weight is provided by the electronic states near the Van Hove saddle points on the zone boundary. However, the weighting factor $1-f_{0}(\vec{k})$ in Eq.~\eqref{eq:deltachi}, which vanishes on the zone boundary, suppresses the contribution from the boundary to $\delta\tilde{\chi}$. As a result, $\delta\tilde{\chi}$ is largely determined by the negative interband term in $I(\vec{k},T)$ and therefore favors A-type AFM (i.e. $ \delta\tilde\chi>0$). Conversely, the conduction-band VHS resides well inside the Brillouin zone, where $1-f_0(\vec{k})$ is appreciable. The logarithmically divergent density of states then amplifies the positive intraband contribution, resulting in $\delta\tilde{\chi}<0$ and stabilizing the FM order.

Next, we examine the spin anisotropy $K$, which dictates whether the magnetic moments align out-of-plane ($K < 0$) or in-plane ($K > 0$). Because the integral in Eq.~\eqref{eq:K} for $K$ is weighted by $f_0(\vec{k})$, the spin orientation is exceptionally sensitive to the band topology near the zone boundary. To illustrate, we compare the valence-band VHS and Dirac node fillings at $t_\perp=4\alpha$, marked by the horizontal dashed line in Fig.~\ref{fig:BareChi_2}(a). Their respective Fermi surfaces and $f_0(\vec{k})$ distributions are shown in Figs.~\ref{fig:BareChi_2}(b-c). Despite the qualitative similarity of the Fermi surfaces, $f_0(\vec{k})$ strongly localizes the competition between intraband and interband contributions to the zone boundary. As detailed in Fig.~\ref{fig:BareChi_2}(e), the positive intraband part dominates along the boundary $k_x=\pi$. 
Consequently, the intraband contribution dictates the overall sign at the valence-band VHS, stabilizing the in-plane magnetic channel.

\begin{figure*}
\includegraphics[width=0.8\linewidth]{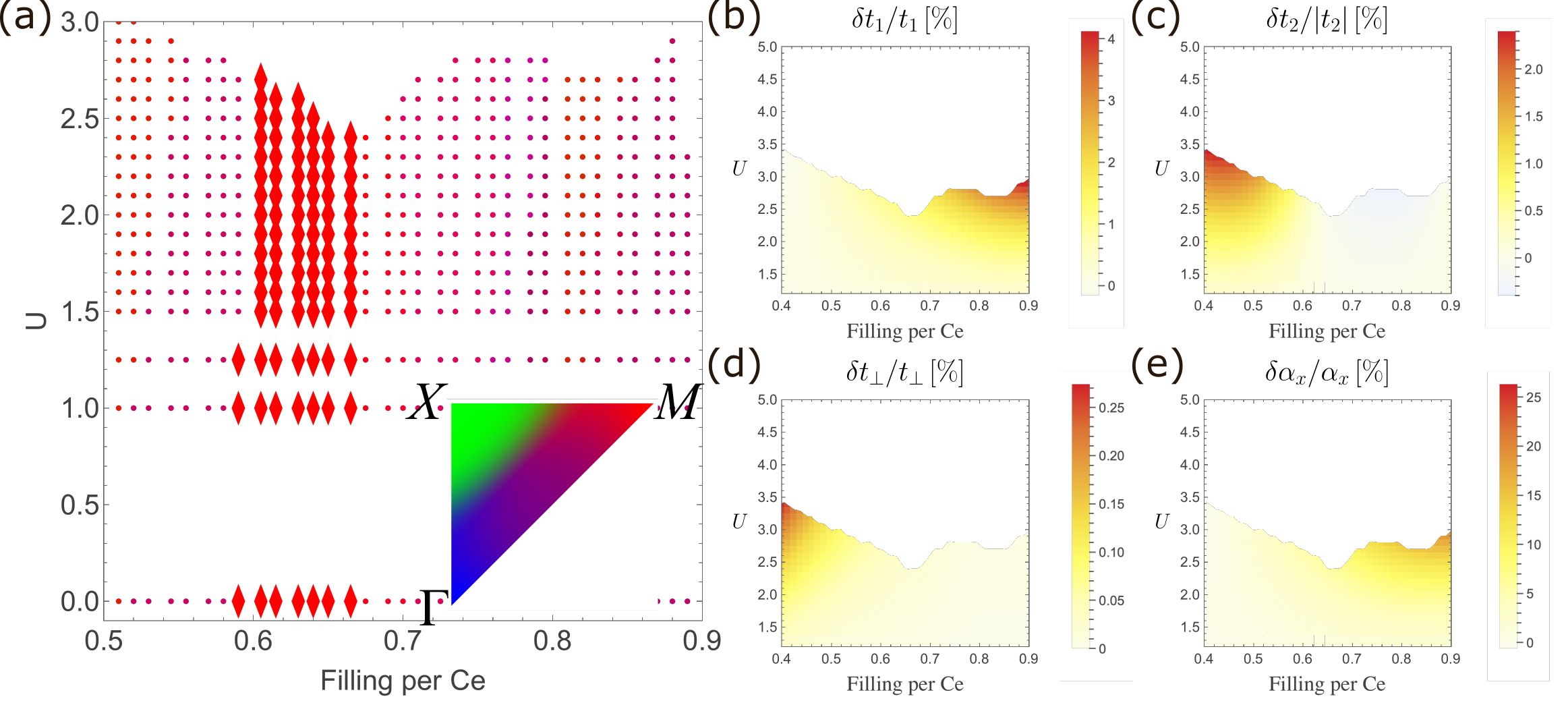}
\caption{\label{fig:FLEXchi_1}FLEX results for the case with $\alpha/t_\perp = 4$ in Fig.~\ref{fig:BareChi_1}. (a) Particle-hole phase diagram according to the leading particle-hole instability in the FLEX approach. The color of symbols in (a) represents the position of the ordering vector $\vec{q}$ in the Brillouin zone, as indicated by the color scheme in the inset. The diamonds represent the commensurate antiferromagnetic leading instabilities. (b-e) The ratio of the self-energy correction to each hopping parameter in the non-interacting Hamiltonian, with the corresponding momentum-dependent form factors indicated above each panel.}
\end{figure*}

At the Dirac node filling, however, the interband contribution to $I(\vec{k},T)$ is strongly enhanced near the band degeneracy points on the zone boundary. As shown in Fig.~\ref{fig:BareChi_2}(f), this interband term surpasses the intraband counterpart near the Dirac points~\citep{Hermite-Hadamard}, rendering $I$ locally negative. This yields a large negative contribution to $K$, which consequently drives a transition from in-plane to out-of-plane A-type AFM order around this filling [Fig.~\ref{fig:BareChi_2}(a)]. We note that this out-of-plane A-type AFM ground state is also obtained using the slave-boson method around the half-filling~\citep{Nico2026}.

Since $\tilde{\chi}^{\rm FM}_{z}-\tilde{\chi}^{\rm FM}_{xy}=K$, the FM anisotropy is governed by the same competition between intraband and interband contributions. Near the conduction-band VHS, $f_0(\vec{k})$ is negligible as shown in Fig.~\ref{fig:BareChi_2}(d), heavily suppressing the divergent intraband term. Meanwhile, a finite region around the zone boundary provides an interband contribution favoring the out-of-plane channel. Being largely temperature-independent, this interband term narrowly dominates at $T=0.01$ stabilizing the out-of-plane FM state as shown in Fig.~\ref{fig:BareChi_2}(g) while the in-plane FM state by the intraband contribution is delayed to much lower temperature.

Two remarks are in order regarding the competition near the conduction-band VHS. First, we find that the delicate balance between the intraband and interband terms requires high momentum-grid resolution. While a coarser grid may yield an apparent in-plane channel [Fig.~\ref{fig:BareChi_2}(a)], our grid-convergence study (Appendix~\ref{App:t_perp>>alpha}) confirms that the out-of-plane order remains dominant at $T=0.01$. Second, this out-of-plane state gives way to the in-plane channel at even lower temperatures in the end. As shown in Appendix~\ref{App:t_perp>>alpha}, the divergent DOS at the VHS eventually amplifies the intraband contribution at much lower temperature, causing the in-plane FM channel to overtake the out-of-plane one. However, the stability of this uniform ($\vec{q}=0$) in-plane phase is strongly challenged by competing incommensurate instabilities arising from nesting between the Van Hove saddle points. Consequently, the parameter space for a stable $\vec{q}=0$ in-plane FM order is severely restricted.

Therefore, within the investigated temperature regime, the leading $\vec{q}=(0,0)$ instabilities for $t_\perp \gg \alpha$ are the out-of-plane FM order near the conduction-band VHS and the A-type AFM order near the valence-band VHS and the Dirac node. For the A-type AFM, a transition from in-plane to out-of-plane spin orientation occurs around the filling of the Dirac node.

\section{Particle-hole instabilities in the fluctuation-exchange approximation}

Many-body correlations may suppress or enhance the competition between
the ph channels compared to the RPA results. In the FLEX approximation, such
many-body effects are self-consistently accounted for through self-energy corrections to the Green's function, which modify the band structure and thereby affect the hierarchy of the particle-hole channels. It is calculated through 
\begin{equation}
[\Sigma(k)]_{ik}=-\sum_{j,l}\int_{q}[\Gamma(q)]_{ij;kl}[G(k-q)]_{jl},\label{eq:Selfenergy}
\end{equation}
where the effective interaction $\Gamma$ is obtained by 
\begin{equation}
\Gamma(q)=g\bigg[\chi(q)\frac{1}{1-g \chi(q)}-\frac{1}{2}\chi(q) \bigg]g,\label{eq:Gamma}
\end{equation}
with $\chi$ in Eq.~\eqref{eq:chi}. $g$ is the $8\times8$ antisymmetric matrix, which becomes $\tilde{g}$ under the transformation in Eq.~\eqref{eq:chi_phchannel} 
(see Appendix~\ref{App:interactionMatrix} for the explicit expression of $g$).
The second term of $\Gamma(q)$ in Eq.~\eqref{eq:Gamma} compensates for the double-counting at the one-loop level. The Fock exchange self-energy, which is written as $-[g]_{ij;kl}\int_{k}[G(k)]_{jl}$, is not included in Eq.~\eqref{eq:Selfenergy} as it can be accounted for by redefining the chemical potential by enforcing the particle number conservation. Unlike the RPA, the susceptibility matrix $\tilde{\chi}$ for the intralayer ph channels
is computed using the dressed Green's function $G(k)=(G_{0}(k)^{-1}-\Sigma(k))^{-1}$ rather than the bare Green's function $G_{0}(k)$.

The static part of the dressed susceptibility $\chi(q)(1-g \chi(q))^{-1}$ appearing in Eq.~\eqref{eq:Gamma} diverges if $g \chi(q)$ with $q=(0,\vec{q})$ has a unit eigenvalue at some momenta $\vec{q}$. The associated eigenvector corresponds to the leading ph fluctuation. Thus, we discuss the ph instability in the FLEX approximation and compare it with the RPA result in terms of the leading eigenvalue and the eigenvector of $g \chi(0,\vec{q})$.

\begin{figure*}
\includegraphics[width=0.8\linewidth]{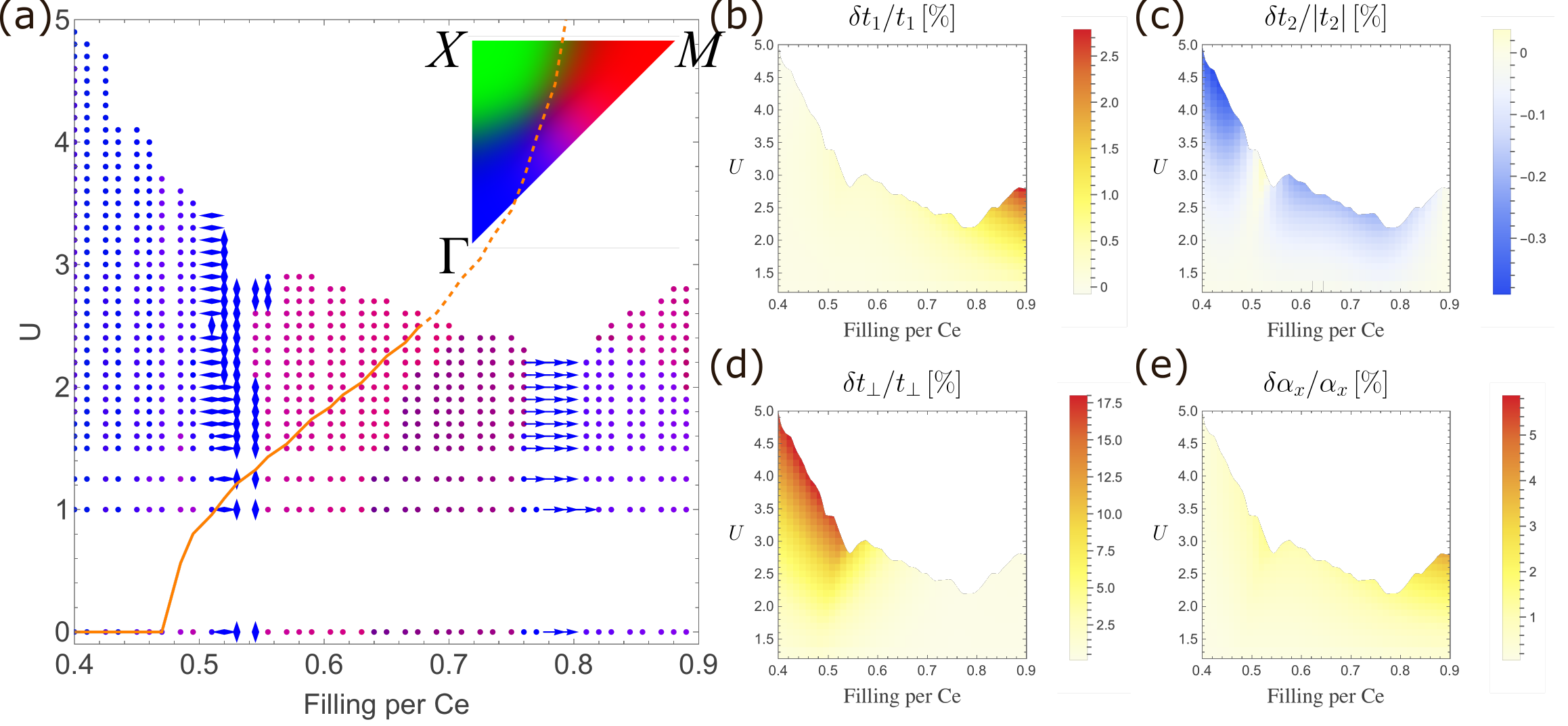}
\caption{\label{fig:FLEXchi_2}FLEX results for the case with $t_\perp/\alpha = 3.8$ in Fig.~\ref{fig:BareChi_2}. (a) Particle-hole phase diagram according to the leading particle-hole instability in the FLEX approach. The color of symbols in (a) represents the position of the ordering vector $\vec{q}$ in the Brillouin zone, as indicated by the color scheme in the inset. The arrows and diamonds represent the commensurate ferromagnetic and antiferromagnetic leading instabilities. The orange line marks the Lifshitz transition (the shrinkage of a Fermi pocket at the $\Gamma$ point) induced by the Hubbard interaction. The orange dashed line corresponds to where the required Hubbard $U$ is estimated over the critical $U_c$. (b-e)  The ratio of the self-energy correction to each hopping parameter in the non-interacting Hamiltonian, with the corresponding momentum-dependent form factors indicated above each panel. Constrained by available computational resources, the momentum space was restricted to a $128 \times 128$ grid, whereas a $256 \times 256$ grid was used for the RPA calculations in Fig.~\ref{fig:BareChi_2}.}
\end{figure*}

\subsection{Dominant spin-orbit coupling regime}
We first investigate the ph instability in the FLEX approximation when the Rashba-type spin-orbit coupling is much stronger than the interlayer hopping. 

Figure~\ref{fig:FLEXchi_1} shows the result obtained with the parameter set along the $\alpha/t_\perp = 4$ line in Fig.~\ref{fig:BareChi_1}(a). The diamond markers and the color gradient have the same meaning as in Fig.~\ref{fig:BareChi_1}. Only the result below a critical value of Hubbard $U$ at each filling is presented, above which the dressed Green's function satisfying Eq.~\eqref{eq:chi} and Eqs.~(\ref{eq:Selfenergy}-\ref{eq:Gamma}) does not converge, signaling the onset of the strong-coupling regime.

Figure~\ref{fig:FLEXchi_1}(a) illustrates the ph phase diagram determined by the leading ph instability channel associated with the largest eigenvalue of $g \chi(q)$.  As shown, increasing Hubbard $U$ does not induce a dramatic change of the ordering vector of the leading ph instability, and thus it is qualitatively similar to the RPA result, which corresponds to the result at $U=0$ in Fig.~\ref{fig:FLEXchi_1}(a), overall even around the Van Hove fillings. Specifically, the symmetry of the ordering vector at a given filling is found to be unchanged in most cases, and the range of the filling for the emergence of the commensurate ordering and the orientation of the magnetic moments remain mostly intact relative to the RPA result.

The qualitative similarity between the FLEX and the RPA results can be ascribed to the small self-energy correction. Due to the time-reversal and the inversion symmetry, the self-energy takes the same form as the normal-state Hamiltonian, i.e.
\begin{align}
\Sigma(k)=&\,\Sigma_{0}(k)\tau_0s_0+\Sigma_{x}(k)\tau_xs_0\nonumber\\
&+\Sigma_{zx}(k)\tau_zs_x+\Sigma_{zy}(k)\tau_z s_y,
\end{align}
and thus renormalizes the hopping amplitudes $t_1(=1)$, $t_2$, $t_\perp$, and $\alpha$. Figures~\ref{fig:FLEXchi_1}(b-e) show the relative changes of the four hopping amplitudes by the self-energy $\Sigma(i \pi T,\vec{k})$ at the lowest fermionic Matsubara frequency with respect to their bare values. As shown, the corrections are negligible in general and even at the Van Hove filling.

Because of the small self-energy correction in the bilayer Rashba model in the limit of the strong Rashba-type spin-orbit coupling, the leading ph instability in the non-interacting limit persists as the leading instability even in the presence of the Hubbard repulsion of an intermediate strength.

\subsection{Weak spin-orbit coupling regime}

We turn to the case where the interlayer hopping amplitude $t_\perp$ is much larger than the intralayer spin-dependent hopping amplitude $\alpha$. In contrast to the previous case, a Lifshitz transition of the Fermi surface associated with the conduction band can occur around the valence band Van Hove filling as noticed in Sec.~\ref{sec:RPA_tperp>>alpha}. To separate the effects of both anomalies, we consider the case with $t_\perp / \alpha=3.8$ in Fig.~\ref{fig:BareChi_2}(a). The FLEX results along this set of parameters are shown in Fig.~\ref{fig:FLEXchi_2}.

Figure~\ref{fig:FLEXchi_2}(a) illustrates the ph phase diagram. We note the appearance of a ferromagnetic state with in-plane magnetic moments at $U=0$ around the filling  for the conduction band Van Hove singularity. It is an artifact of the finite grid resolution arising from the employment of a coarser grid due to the limited computational resources. The broadening of the electronic bands by the interaction resolves this issue, and the leading ph instability at this filling is returned to the out-of-plane ferromagnetic channel consistent with the RPA result in Fig.~\ref{fig:BareChi_2}.

The in-plane A-type AFM instability at the filling at the valence band Van Hove singularity appearing at $U=0$ is replaced by the out-of-plane A-type AFM instability. Note that the RPA phase diagram in Fig.~\ref{fig:BareChi_2}(a) also exhibits such a change of the orientation of the magnetic moment with increasing $t_\perp$ at this filling. As discussed below, it is in line with the considerable enhancement of the self-energy correction to the interlayer hopping $t_\perp$ in this range of filling.

Figures ~\ref{fig:FLEXchi_2}(b-e) illustrate the relative self-energy correction to each hopping in the non-interacting Hamiltonian. At fillings below about $0.48$, where the Lifshitz transition occurs in the non-interacting limit, the Fermi surface is composed of a single Fermi pocket. This results in a smaller particle-hole susceptibility than in cases with two pockets, and critical $U_c$ appears to be larger. As a result, electrons can acquire considerable self-energy corrections before the critical $U_c$. In particular, the interlayer hopping $t_\perp$ receives a large enhancement which is found to be as much as $20$ percent of its bare value. The enhanced $t_\perp$ pushes the conduction band around the $\Gamma$ point upward, and thus the Lifshitz transition can be brought about as the  interaction strength increases, which is consistent with results from dynamical mean-field and quantum Monte Carlo calculations in multi-band Hubbard models~\citep{Karakuzu2012,Yanagi2014}. The orange line in Fig.~\ref{fig:FLEXchi_2}(a) marks the interaction-induced Lifshitz transition.

\section{Summary and Discussion}
We have studied the effect of the on-site Hubbard interaction on the particle-hole instability of the Fermi liquid phase in the bilayer Rashba model subject to non-symmorphic symmetries by comparing results obtained within the RPA and FLEX approximations. In particular, we have focused on fillings where the Fermi surface comes close to the time-reversal-invariant $X$ point. Here the interplay of interlayer and Rashba-type spin-dependent hoppings creates a complicated fermiology. Specifically, the conduction and valence bands touch at a Dirac nodal point at $X$, and the usual Van Hove saddle point is split into so-called type-II Van Hove singularities in each band. As a result, the Fermi surface undergoes Lifshitz transitions as the chemical potential is tuned through these features.

In the limit of the strong Rashba-type spin-dependent hopping, the RPA yields a phase diagram where the leading particle-hole instability arises with an ordering vector around the $M(\pi,\pi)$ point in the Brillouin zone. In most cases, the leading instability is an incommensurate spin-density wave because of its itinerant origin. A leading commensurate antiferromagnetic channel  appears at the filling below the Van Hove filling arising from the Van Hove saddle points on the edges of the Brillouin zone. It is characterized by the out-of-plane spin polarization due to the dominant intraband nesting. This is reminiscent of the commensurate antiferromagnetic instability of the single-layer Rashba model~\citep{Greco2020}. The appearance of a small Fermi pocket around the Dirac nodal point at higher fillings destabilizes the commensurate antiferromagnetic instability. The FLEX approach yields results similar to those obtained within the RPA, and the self-energy corrections to the hopping amplitudes turn out to be negligible. 

In contrast, the phase diagram in the limit of strong interlayer hopping $t_\perp$ exhibits more diverse features through which the effect of the non-symmorphic symmetries is incorporated into the model~\citep{CLee2024}. The ordering vector of the leading particle-hole channel may lie in different regions of the first Brillouin zone, but only those with ordering vectors around the $\Gamma(0,0)$ point are significant at fillings around the Van Hove singularities and the Dirac node level. In particular, A-type antiferromagnetic channels are stabilized at fillings between the Van Hove singularity from the saddle points on the edges of the Brillouin zone and the Dirac node level. The competition between the in-plane and the out-of-plane A-type antiferromagnetic channels is sensitive to the band structure around the edges of the Brillouin zone. The out-of-plane A-type antiferromagnetic channel takes over the in-plane antiferromagnetic channel only when the Fermi level is very close to the Dirac node level. The enhancement of the contribution from the Brillouin zone edges due to the non-symmorphic symmetries also suppresses the in-plane ferromagnetic instability and postpones its emergence to lower temperatures at the fillings around the conduction band Van Hove singularities. The particle-hole phase diagram remains almost unchanged upon including the Hubbard interaction within the FLEX approximation. However, the interaction provides a particularly significant correction to the interlayer hopping, leading to a Lifshitz transition associated with the shrinkage of a Fermi pocket at the $\Gamma$ point.

The bilayer Rashba model considered here has served as a basis for understanding the exotic multiple superconducting phases in CeRh$_2$As$_2$, where the Rashba-type spin-dependent hopping is believed to play a significant role~\citep{Khim2021,Carsten2026,Nogaki2022}. Meanwhile, the antiferromagnetic signatures observed in NMR and NQR measurements on the early-stage samples were originally interpreted as evidence for the out-of-plane A-type antiferromagnetic state with an ordering vector at the $\Gamma(0,0)$ point~\citep{Kibune2022,Ogata2023,Ogata2024}. A very recent NQR measurement on high-quality samples has revised the interpretation to the A-type antiferromagnetic order with an incommensurate modulation~\citep{Ogata2026}. The presence of an incommensurate modulation is also supported by a recent ultrasound result~\citep{Galeski2026}. In our RPA and FLEX analysis, the $\vec{q}=(0,0)$ A-type antiferromagnetic state appears in the very narrow range of fillings between the Van Hove singularity and the Dirac node energy only when the interlayer hopping is much larger than the Rashba-type spin-dependent hopping, while incommensurate orderings are favored in most fillings. We note that another theoretical study using the FLEX approximation has also found the same A-type antiferromagnetic instability at fillings near the Dirac-node energy at the $M(\pi,\pi)$ point and shown that it competes with a ferromagnetic instability~\citep{Nogaki2026}. 

The availability of the A-type antiferromagnetic state in a very restricted region of parameter space is consistent with the experimental observations, especially given the fragility of the antiferromagnetic state under pressure~\citep{Pfeiffer2024Pressure}, suggesting that the antiferromagnetic state is highly sensitive to disorder, which causes a variation of microscopic parameters.

It is worthwhile to note that the presence of strong interlayer hopping amplitudes does not contradict the presence of two nearly-degenerate Cooper pairing channels. It is due to the non-symmorphic symmetry of the crystal, which enforces the vanishing of the interlayer hopping on the edges of the Brillouin zone, enabling the near-degeneracy of two Cooper pairing channels when the Fermi level is close to the Van Hove saddle points on the edges of the Brillouin zone. This also provides an explanation for the anomalously steep phase boundary of the high-field superconducting phase in CeRh$_2$As$_2$~\citep{CLEe2026}.

\textit{Acknowledgment}---The work at SNU was supported by the National Research Foundation of Korea (NRF) grants funded by the Korea government (MSIT) (Grant No. RS-2023-NR076715), the Creative-Pioneering Researchers Program through Seoul National University (SNU), and the Center for Theoretical Physics. CL and PMRB were supported by the Marsden Fund Council from Government funding, managed by Royal Society Te Ap\={a}rangi, Contract No. UOO2222.







\bibliography{ref}

\begin{thebibliography}{38}
\bibitem [{Her()}]{Hermite-Hadamard}%
  \BibitemOpen
  \href@noop {} {}\bibinfo {note} {The concavity of the function
  $g(x)={\rm{sech}}^{2}(x)$ within $|x|<{\rm{arctanh}}\frac{1}{\sqrt{3}}$
  ensures that the Hermite-Hadamard inequality $\frac{g(x)+g(y)}{2}\le
  \frac{1}{y-x}\int_{x}^{y}g(t){\rm d}t$ holds in the domain specified by
  $|x|,|y|<{\rm{arctanh}}\frac{1}{\sqrt{3}}$, where $\int_{0}^{y} g(t){\rm
  d}t=\tanh{y}$. The condition $|x|,|y|<{\rm{arctanh}}\frac{1}{\sqrt{3}}$ is
  satisfied right around the Dirac nodal point where the conduction band and
  the valence band become degenerate when the Fermi level coincides with the
  Dirac point.}\BibitemShut {Stop}%
\end{thebibliography}

\appendix
\begin{widetext}
\section{Matrix representation of the Hubbard interaction}\label{App:interactionMatrix}
The Hubbard interaction of a bilayer system can be represented by a $16\times16$ matrix. Considering that it is an on-site interaction, the ``interlayer'' components can be ruled out which reduces the matrix to an $8\times8$ matrix of the following form: 
\begin{equation}
g=\left(\begin{array}{c|cccc|cccc}
 & (A\uparrow A\uparrow) & (A\uparrow A\downarrow) & (A\downarrow A\uparrow) & (A\downarrow A\downarrow) & (B\uparrow B\uparrow) & (B\uparrow B\downarrow) & (B\downarrow B\uparrow) & (B\downarrow B\downarrow)\\
\hline A\uparrow A\uparrow &  &  &  & U\\
A\uparrow A\downarrow &  &  & -U & \\
A\downarrow A\uparrow &  & -U &  & \\
A\downarrow A\downarrow & U &  &  & \\
\hline B\uparrow B\uparrow &  &  &  &  &  &  &  & U\\
B\uparrow B\downarrow &  &  &  &  &  &  & -U\\
B\downarrow B\uparrow &  &  &  &  &  & -U\\
B\downarrow B\downarrow &  &  &  &  & U
\end{array}\right).
\end{equation}
Projection onto the space of the intralayer particle-hole channels, represented by matrices $\{\frac{1}{2}\tau_{\mu}s_{\nu}|\mu\in\{0,z\},\nu\in\{0,x,y,z\}\}$, is obtained as
\begin{equation}
[\tilde{g}]_{MN}=\sum_{i,j,k,l}M_{ji}g_{ij;kl}N_{kl},\label{eq:chi_phchannel}
\end{equation}
with $M,N\in\{\frac{1}{2}\tau_{\mu}s_{\nu}|\mu\in\{0,z\},\nu\in\{0,x,y,z\}\}$. Here, $g_{ij;kl}=0$ if the pair $(i,j)$ or the pair $(k,l)$ do not share a common layer index.
\section{$\tilde{\chi}$ at $\vec q=0$ and $\vec q=(\pi,\pi)$ for spin channels}
\label{App:chi_at_commensurate}
We present the non-trivial terms of the susceptibility matrix at $\vec q=0$ and $\vec q=(\pi,\pi)$. At these high-symmetry points, the susceptibility is completely diagonalized and the particle-hole channel associated with the \emph{most negative} component of the susceptibility corresponds to the leading instability channel of the Fermi liquid. 

As the channels indicating charge modulation are not supported by the repulsive Hubbard interaction, we focus on the spin channels here.

Two sub-blocks $\tilde{\chi}_\pm$ of the susceptibility matrix are given by
\begin{align}
\tilde{\chi}_{+}(\vec{q}=0)= & \int_{\vec k}\bigg[\frac{\tanh\frac{\xi_{\vec{k},+}}{2T}-\tanh\frac{\xi_{\vec{k},-}}{2T}}{\xi_{\vec{k},+}-\xi_{\vec{k},-}}-\sum_{\lambda=\pm}\frac{{\rm sech}^{2}\frac{\xi_{\vec{k},\lambda}}{2T}}{4T}\bigg]\left(\begin{array}{ccc}
\tau_{0}s_{z} & \tau_{z}s_{x} & \tau_{z}s_{y}\\
\hline \frac{|\varepsilon_{x,\vec{k}}|^{2}-|\vec{\alpha}_{\vec{k}}|^{2}}{|\varepsilon_{x,\vec{k}}|^{2}+|\vec{\alpha}_{\vec{k}}|^{2}}\\
 & -\frac{|\varepsilon_{x,\vec{k}}|^{2}}{|\varepsilon_{x,\vec{k}}|^{2}+|\vec{\alpha}_{\vec{k}}|^{2}}\\
 &  & -\frac{|\varepsilon_{x,\vec{k}}|^{2}}{|\varepsilon_{x,\vec{k}}|^{2}+|\vec{\alpha}_{\vec{k}}|^{2}}
\end{array}\right),\\
\tilde{\chi}_{-}(\vec{q}=0)= & \int_{\vec k} \bigg[\frac{\tanh\frac{\xi_{\vec{k},+}}{2T}-\tanh\frac{\xi_{\vec{k},-}}{2T}}{\xi_{\vec{k},+}-\xi_{\vec{k},-}}-\sum_{\lambda=\pm}\frac{{\rm sech}^{2}\frac{\xi_{\vec{k},\lambda}}{2T}}{4T}\bigg]\left(\begin{array}{ccc}
\tau_{z}s_{z} & \tau_{0}s_{x} & \tau_{0}s_{y}\\
\hline -1\\
 & \frac{|\varepsilon_{x,\vec{k}}|^{2}}{|\varepsilon_{x,\vec{k}}|^{2}+|\vec{\alpha}_{\vec{k}}|^{2}}\\
 &  & \frac{|\varepsilon_{x,\vec{k}}|^{2}}{|\varepsilon_{x,\vec{k}}|^{2}+|\vec{\alpha}_{\vec{k}}|^{2}}
\end{array}\right),
\end{align}
at $\vec{q}=0$. The first row of the matrix indicates the associated channels. Eqs.~(\ref{eq:kernel}-\ref{eq:K}) in the main text are derived from these two expressions.

Meanwhile, the two sub-blocks become identical at $\vec{q}=(\pi,\pi)$ in the current model---even in the three-dimensional case---and are written as

\begin{equation}
\chi_{+(-)}(\pi,\pi)= \int_{\vec k} \bigg[\frac{\tanh\frac{\xi_{\vec{k},+}}{2T}-\tanh\frac{\xi_{\vec{k}+\vec{q},-}}{2T}}{\xi_{\vec{k},+}-\xi_{\vec{k}+\vec{q},-}}-\sum_{\lambda=\pm}\frac{\tanh\frac{\xi_{\vec{k},\lambda}}{2T}-\tanh\frac{\xi_{\vec{k}+\vec{q},\lambda}}{2T}}{2(\xi_{\vec{k},\lambda}-\xi_{\vec{k}+\vec{q},\lambda})}\bigg]\left(\begin{array}{ccc}
\tau_{0(z)}s_{z} & \tau_{z(0)}s_{x} & \tau_{z(0)}s_{y}\\
\hline -\frac{\vec{\alpha}_{\vec{k}}\cdot\vec{\alpha}_{\vec{k}+\vec{q}}}{\delta_{\vec{k}}\delta_{\vec{k}+\vec{q}}}\\
 & 0\\
 &  & 0
\end{array}\right),
\end{equation}
with $\delta_{\vec{k}}=(\varepsilon^2_{x,\vec k}+\varepsilon^2_{y,\vec k}+|\vec{\alpha}_{\vec k}|^2)^{1/2}$. In the model we consider in the main text, $\vec{\alpha}_{\vec{k}} \cdot \vec{\alpha}_{\vec{k}+\vec{q}} \le 0$ for all $\vec{k}$. Therefore, the two-component  antiferromagnetic particle-hole channel represented by $\tau_{0}s_z$ and $\tau_{z}s_z$ where the magnetic moments are polarized along the out-of-plane direction becomes the leading instability when the intraband contribution is more significant than the interband one. Otherwise, the four-fold degenerate antiferromagnetic channels with active in-plane magnetic moments ($\tau_{0}s_{x}$, $\tau_{0}s_{y}$, $\tau_{z}s_{x}$, and $\tau_{z}s_{y}$) become the strongest instability among the particle-hole channels at $\vec{q}=(\pi,\pi)$.

As shown above, the hierarchy between the ph channels with ordering vector at $(0,0)$ and $(\pi,\pi)$ is determined by which of the intraband and interband contributions is dominant. In particular, when $\vec{q}=(0,0)$, $\{\tanh({\xi_{\vec{k}, +}/(2T)})-\tanh({\xi_{\vec{k}+\vec{q}, -}/(2T)}) \}/(\xi_{\vec{k}, +}-\xi_{\vec{k}+\vec{q}, -})$ in the integrand of the interband coupling, which governs the overall divergence of the integrand, also gives rise to a $\log^{2}(\Lambda/T)$ behavior at high temperature and saturates to a value order of $\log^{2}(\Lambda/\delta E)$ where $\delta E\approx\rm max[\xi_{\vec{k}_{\rm cVHS},+},\xi_{\vec{k}_{\rm vVHS},-}]$. $\xi_{\vec{k}_{\rm cVHS},+}$ and $\xi_{\vec{k}_{\rm vVHS},-}$ are the energy levels of the Van Hove saddle points of the conduction and the valence bands, respectively. Therefore, it is likely to be maximized between two Van Hove fillings. Meanwhile, the intraband term is almost proportional to the density of states, and thus it is minimized around the Dirac node level which is always located between two Van Hove fillings. Therefore, we can expect the dominance of the interband contribution at a filling between two Van Hove singularities when it comes to the ordering with $\vec{q}=(0,0)$.
 
\section{Further details of RPA results}
\subsection{$\alpha \gg t_\perp$: Stability of the commensurate order}
\label{App:alpha>>t_perp}
Fig.~\ref{Appfig:AppFig1} shows the particle-hole phase diagram in the RPA over a range of $t_2$ at $\alpha=0.4$ and $t_\perp=0.1$. It appears to be more or less particle-hole symmetric around half filling. The commensurate antiferromagnetic instability with the ordering vector $\vec{q}=(\pi,\pi)$ is generally found in a narrow region that approaches the line of Van Hove filling and expands as the magnitude of $t_2$ increases. However, it is likely to yield to an incommensurate ordering beyond (or below) the valence band (conduction band) Van Hove singularity when $t_2<0$ ($t_2>0$). This is because of the appearance of a Fermi pocket around the Dirac node which enables an additional particle-hole nesting as explained in the main text.

\begin{figure}
\includegraphics[width=0.45\columnwidth]{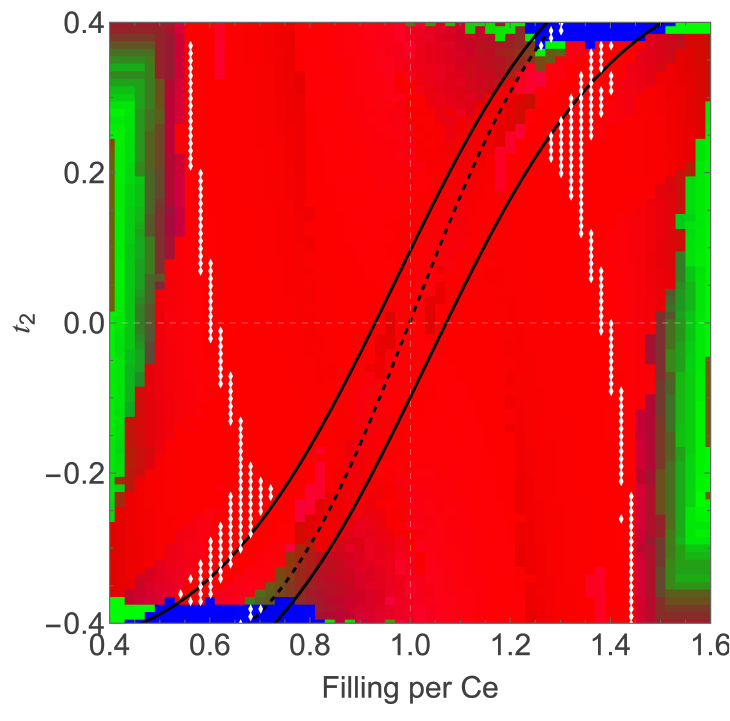}
\caption{Particle-hole phase diagram with respect to fillings and $-0.4\le t_{2}\le0.4$ at $t_{\perp}=0.1$ and $\alpha=0.4$. The black lines denote the fillings at the valence band and the conduction band Van Hove singularities at the corresponding parameters, while the black dashed line traces the filling at which the Fermi level coincides with the Dirac nodal point at the $X=(\pi,0)$ point. The vertically elongated diamonds indicate that the ordering vector of the leading instability is located exactly at a time-reversal invariant momentum $M(\pi,\pi)$. The overall background color represents the position of the ordering vector $\vec{q}$ in the Brillouin zone, following the same color scheme as in Fig.~\ref{fig:FLEXchi_1}.}\label{Appfig:AppFig1}
\end{figure}

\subsection{$t_\perp \gg \alpha$: Grid size dependence}\label{App:t_perp>>alpha}
Here we present the grid-convergence study for $K$~in~Eq.~\eqref{eq:K}, which demonstrates that the sign of $K$ is sensitive to the momentum-space resolution of the grid and that the out-of-plane magnetic configuration ($K<0$) is robust in the thermodynamic limit.

For the results presented in the main text, a $128\times128$ momentum-space grid is used in general, while Fig.~\ref{fig:BareChi_2}(a) is obtained from a $256\times256$ momentum space grid for improved convergence.

The result we obtain from $128\times128$ grid is displayed in Figure~\ref{Appfig:Appfig2}(a). The prominent difference from the $256\times256$ grid occurs at fillings around the conduction band Van Hove singularity. As shown in Fig.~\ref{Appfig:Appfig2}(a), the out-of-plane and the in-plane ferromagnetic instabilities appear randomly, reflecting ill convergence. This ill-convergence arises due to the prefactor $f_0(\vec{k})$ in the integrand for $K$ in Eq.~\eqref{eq:K}. Figure~\ref{Appfig:Appfig2}(b) illustrates $K$ evaluated using several different grids at the filling marked by a green circle in Fig.~\ref{Appfig:Appfig2}(a). Without the prefactor $f_0$, the values of $K$ obtained using the $128\times128$ grid agree well with those obtained using finer grids at $T=0.01$. In contrast, it deviates significantly from the accurate value when $f_0$ is included, while $256\times256$ grid yields fairly accurate $K$ down to $T=0.005$. 

These results suggest that the coarser grid misses particularly the interband contribution from the electronic states near the Dirac nodes and gives a spuriously positive $K>0$. Denser grids resolve this artifact and ensure  $K<0$ (out-of-plane) correctly across the parameter range presented in the main text.

\begin{figure}
\includegraphics[width=0.75\columnwidth]{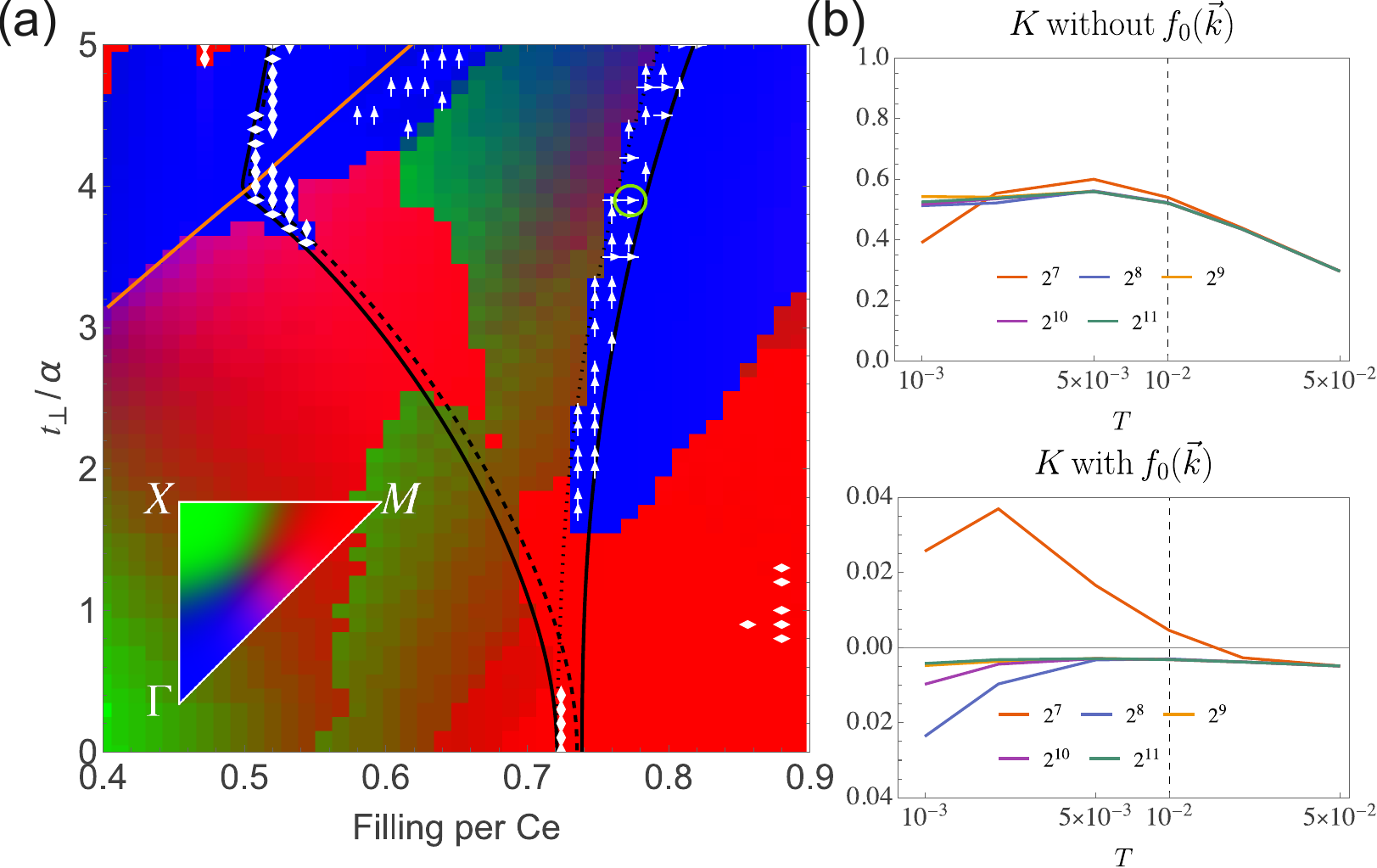}
\caption{\label{Appfig:Appfig2}(a) Same as Fig.~\ref{fig:BareChi_2}(a) but with a $128\times128$ momentum space grid. (b) The convergence of $K$ in the presence/absence of the prefactor $f_0(\vec{k})$ in the integrand in Eq.~\eqref{eq:K} evaluated at different grids.}
\end{figure}
\end{widetext}
\clearpage
\end{document}